# Geocenter Motion Estimated from GPS Array Observations Using Optimal Sequence Estimation

Jingming Li[1,2] Zhifeng Chen[1] Hao Ding[1*] Weiping Jiang[3] Jiancheng Li[2,4]

[1] School of Earth and Space Science and Technology, Wuhan University, Wuhan, China, 430072

[2] School of Geodesy and Geomatics, Wuhan University, Wuhan, China, 430079

[3]GNSS Research Center, Wuhan University, Wuhan, China, 430079

[4]Central South University, Changsha, China, 410083

***Corresponding author:** Hao Ding (dhaosgg@whu.edu.cn)

## Key Points:

1 Independent geocenter motion (GCM) estimation from GPS is achieved using a new optimal sequence estimation (OSE) strategy.

2 OSE-based GPS-GCM yields annual/semiannual periods closer to 1/0.5yr, with higher SNR and more robust amplitudes than SLR.

3 GPS-GCM offers improved temporal detail, providing a stronger basis for studying mass redistribution and the dynamic reference frame.

## Abstract

Geocenter motion (GCM) describes the temporal variation of the Earth's center of mass relative to the origin of a terrestrial reference frame. GCM serves as an integrated indicator of global mass redistribution and is indispensable for the dynamic realization of the terrestrial reference frame.

Although multiple space geodetic techniques can be used to estimate GCM, discrepancies remain among techniques, particularly in the vertical component. Previous studies have shown that GPS alone often fails to recover GCM consistent with Satellite Laser Ranging (SLR). To address these challenges, we propose a GPS-based GCM estimation strategy using Optimal Sequence Estimation (OSE). After correcting for the direct surface loading effects on GPS displacements, GPS-GCM is independently estimated from 3D GPS displacement observations. Relative to SLR-derived GCM, the resulting GPS-GCM exhibit annual variations that more closely match the expected 1-year periodicity, with substantially reduced noise across all components. The annual amplitudes in the X, Y, and Z directions are 1.86 ± 0.10 mm, 2.32 ± 0.11 mm, and 3.57 ± 0.10 mm, respectively, the Z component showing notably improved robustness. Two key advances emerge from comparison with previous studies: (1) a significantly enhanced signal-to-noise ratio within the same frequency bands, and (2) a daily time resolution that enables the capture of rapid GCM variations. These results demonstrate that GPS-GCM derived using OSE provides a stable, long-term solution for monitoring global geocenter motion.

## Plain Language Summary

Geocenter motion (GCM) describes how the Earth’s center of mass shifts as mass moves among the solid Earth, atmosphere, and oceans. Accurate GCM estimates are important for understanding global mass redistribution and for maintaining a stable and dynamically realized terrestrial reference frame. At present, GCM is mainly obtained from Satellite Laser Ranging (SLR), but SLR results can be affected by sparse station coverage and limited temporal resolution. GRACE gravity missions provide only indirect constraints. GPS offers dense and continuous global observations, making it a promising data source for GCM studies. Here, we introduce an Optimal Sequence Estimation (OSE) method to directly estimate GCM from 3D GPS displacement observations. After correcting surface loading effects on GPS displacements, OSE produces daily GCM time series with enhanced stability. The derived GPS-GCM better resolves the expected annual signal and exhibits reduced noise across multiple frequency bands compared with commonly used SLR solutions. The record from 1996 to 2024 forms the longest continuous GCM series to date. These results demonstrate that OSE-based GPS-GCM provides an improved observational approach for long-term monitoring of global mass redistribution and contributes to the dynamic realization of the terrestrial reference frame.

# 1 Introduction

The Earth’s center of mass (CM) represents the mass center of the entire Earth system, including the solid Earth, oceans, and atmosphere, while geocenter motion (GCM) describes the relative motion between the Earth’s geometric center (CF) and the CM (Altamimi et al., 2002; Cheng et al., 2013). GCM exhibits pronounced periodic variations primarily driven by internal and external mass redistribution, with large-scale surface mass changes as the dominant contributors. Consequently, GCM provides a critical reference for understanding global mass redistribution (Altamimi et al., 2016; Blewitt et al., 2001). Inaccurate GCM estimates can induce translations or rotations of the ITRF origin or orientation, producing errors comparable to, or exceeding, millimeter-level signals (Kosek et al., 2019; Rebischung et al., 2013) . Therefore, precise GCM determination has long been a central focus in geodesy and underpins the development and application of GPS, SLR, VLBI, and DORIS in geodesy, hydrology, and climate studies (Altamimi et al., 2011; Couhert et al., 2018).

All four space-geodetic techniques can estimate GCM, but substantial discrepancies persist among their time series, particularly in annual signals(Altamimi et al., 2011; Cheng et al., 2013; Malla et al., 1993; Wu et al., 2012). Accuracy depends on both the intrinsic CM sensitivity and the adopted estimation methods. VLBI achieves only centimeter-level precision, insufficient for millimeter-scale GCM (Klopotek et al., 2020). DORIS is limited by observation geometry, and orbit modeling errors may contaminate geocenter translations (Couhert et al., 2018). SLR and GPS are generally more suitable for GCM determination. SLR is highly CM-sensitive and serves as a key reference for defining the ITRF origin (Altamimi et al., 2023; Collilieux et al., 2009). However, the sparse global distribution of SLR stations and its typical 30–60-day temporal resolution limit its ability to resolve higher-frequency GCM variations. In contrast, GPS provides high temporal resolution and dense global coverage. Network shift and degree-1 deformation approaches have been applied to derive GPS-based GCM. Although the degree-1 deformation approach generally performs better than the network shift approach, the estimated results may still vary among studies and can potentially overestimate the true GCM (Lavallée et al., 2006; Nowak et al., 2025; Razeghi et al., 2019). To enhance robustness, previous studies focused on: increasing GPS station number and optimizing spatial distribution (Dong et al., 1997; Wu et al., 2012); joint constraints from multiple space-geodetic techniques (Altamimi et al., 2016; Wu et al., 2012); controlling the truncation degree of spherical harmonic expansions (generally truncated at spherical harmonic degree $\leq 5$, with degrees 2–3 representing an optimal trade-off between signal preservation and noise suppression for GCM estimation) (Deng et al., 2019; Lavallée et al., 2006; Wei & Fang, 2016); and mitigating non-mass-loading effects such as draconitic errors (DRE) and background noise (Ma et al., 2020; Wei et al., 2025). Despite these efforts, GPS-derived GCM still shows pronounced annual deviations, Z-component instability, and higher noise, differing significantly from SLR-based CSR estimates (SLR-GCM). Therefore, deriving reliable GCM from GPS alone remains challenging.

According to harmonic field theory, internal and external excitations generate response signals represented by spherical harmonics $Y_{n,m}$ in observations, consistent with standard representations (Chao & Ding, 2014). Degree-1 harmonics correspond to GCM, including CM motion and inner-core translation; degree-2 harmonics are mainly associated with solid Earth tides, ocean tides, and polar motion (Ding & Chao, 2017; Ding et al., 2021b). Higher-degree harmonics are generally weak, often below background noise (Sulzbach et al., 2022). Oscillations of inner-core translation in degree-1 are difficult to detect with GPS or other surface observations (Crossley, 1992; Ding & Chao, 2015b; Pagiatakis et al., 2007). Therefore, extracting accurate GCM from GPS requires enhancing SNR and suppressing signals from non-target degrees, particularly 2 and 3. Array-based methods, which extract common spherical harmonic-related motion from multiple stations, effectively attenuate non-target signals and enhance SNR. These have been used to extract degree-1 GCM (Rogister et al., 2016), second-degree polar motion ($Y_{2,-1}$), and tidal signals ($Y_{2,m}$) (Chao & Ding, 2014; Desai, 2002; Ding & Chao., 2017; Ding et al., 2021a; Kang et al., 2015; Trupin & Wahr, 1990). Among these, Optimal Sequence Estimation (OSE) (Ding & Shen, 2013) is simple to implement and near-optimal in performance (Majstorović et al., 2019).

OSE relies on the physical representation of time-varying observations via spherical harmonic expansions, linking temporal variations directly to harmonic functions. Using array observations, OSE extracts target signals through spatial filtering based on predefined harmonic patterns, enhancing the SNR of target signals and suppressing contributions from non-target spatial degrees. It has been applied successfully to gravity, GPS displacement, and geomagnetic observations (Ding & Chao, 2015a, 2015b, 2017; Ding & Shen, 2013; Zeng & Shen, 2017, 2018; Zou et al., 2024).

In this study, OSE is applied to multi-station GPS displacement observations to derive noise-reduced, robust GCM series (GPS-GCM). Specifically, we aim to (1) establish the relationship between OSE-extracted displacement coefficients and GCM, and (2) obtain a robust daily-resolved GCM time series.

## 2 Theory and Methods

### 2.1 Geocenter Motion Derived from Multipole Expansion Theory

In the theory of Earth's gravity field, the gravitational potential $U$ can be expanded as a spherical harmonic expansion. The monopole term ($n = 0$) corresponds to the total mass of the Earth system, whereas the dipole term ($n = 1$) describes the position of the Earth’s CM. Higher-degree terms, including the quadrupole ($n = 2$), octupole ($n = 3$), and multipoles of degree $n \geqslant 4$, characterize the Earth’s shape and lateral mass heterogeneity. Because GCM is directly associated with the degree-1 (dipole) term of the gravitational potential, spherical harmonic theory provides the fundamental theoretical framework for estimating GCM(Blewitt, 2003). The multipole expansion of the gravitational potential can be expressed as:

$$Q_{nm} = \iiint_{V_0} \rho(\mathbf{r}) \, r^n Y_{nm}(\Omega) \, dV \tag{1}$$

Here, $\rho(r)$ denotes the mass density ($\text{kg m}^{-3}$), $\mathbf{r}$ is the position vector, $r$ denotes the radial distance of the field point from the CM, $n$ is the spherical harmonic degree, and $Y_n^m(\Omega)$ represents the spherical harmonic functions. The dipole terms associated with GCM ($Q_{10}$, $Q_{11}$) correspond to the displacement of the Earth’s center of mass along the Z direction and within the X–Y plane, respectively. In the Cartesian coordinate system, according to the physical definition of CM, $Z_0 = (1/M)\int \rho(r) z \, dx \, dy \, dz$, where $M$ denotes the total mass of the Earth system. $Q_{10}$ and $Q_{11}$ can be rigorously expressed, and the relationship between $C_{nm}$, $S_{nm}$ and $Q_{nm}$ can be referred to Chao (2005) (Chao, 2005). Therefore, for $n = 1$, the degree-1 Stokes coefficients can be directly related to the Cartesian coordinates of the Earth’s CM as follows：

$$\left(x_0, y_0, z_0\right) = \sqrt{3}a\left(C_{11}, S_{11}, C_{10}\right) \tag{2}$$

This is consistent with previous studies(Crétaux et al., 2002; Heiskanen & Moritz, 1967). Therefore, once the conversion relationship between OSE and the Stokes coefficients is established, GCM can be retrieved.

## 2.2 OSE-Based Geocenter Motion Estimation

In this study, the three components of surface displacement are represented using a real-valued spherical harmonic expansion that is consistent with geoid variations, thereby providing a bridge for constructing the conversion to OSE. The radial and transverse components can be expressed as follows:

$$\begin{cases}
\Delta U_r\left(\theta,\lambda,t\right) = a\sum_{n=1}^{N}\dfrac{h_n^{'}}{1+k_n^{'}}\sum_{m=0}^{n}\left\{\Delta\overline{C}_{nm}\left(t\right)\cos\left(m\lambda\right)+\Delta\overline{S}_{nm}\left(t\right)\sin\left(m\lambda\right)\right\}\overline{P}_{nm}\left(\cos\theta\right) \\
\Delta U_n\left(\theta,\lambda,t\right) = a\sum_{n=1}^{N}\dfrac{l_n^{'}}{1+k_n^{'}}\sum_{m=0}^{n}\left\{-\Delta\overline{C}_{nm}\left(t\right)\cos\left(m\lambda\right)-\Delta\overline{S}_{nm}\left(t\right)\sin\left(m\lambda\right)\right\}\dfrac{\partial\overline{P}_{nm}\left(\cos\theta\right)}{\partial\theta} \\
\Delta U_e\left(\theta,\lambda,t\right) = a\sum_{n=1}^{N}\dfrac{l_n^{'}}{1+k_n^{'}}\sum_{m=0}^{n}m\left\{-\Delta\overline{C}_{nm}\left(t\right)\cos\left(m\lambda\right)+\Delta\overline{S}_{nm}\left(t\right)\sin\left(m\lambda\right)\right\}\dfrac{\overline{P}_{nm}\left(\cos\theta\right)}{\sin\theta}
\end{cases} \tag{3}$$

Here, $n$ is the degree, $m$ is the order, $\theta$ is the co-latitude, $\lambda$ is the longitude, $t$ is the time variable, $a$ is the Earth's radius, $l'_n$, $k'_n$ and $h'_n$ are the load Love numbers, and $\bar{P}_{nm}$ is the fully normalized associated Legendre function following Heiskanen and Moritz. (1967), which satisfies the surface integral $\int Y_{n,m}(\Omega)Y_{n,m}^{*}(\Omega)d\Omega = 4\pi(2-\delta_{m0})$.

It should be noted that OSE uses the orthogonality normalized $Y_{nm}$, with the conversion relationship given as follows:

$$Y_{n,m}(\theta,\lambda) = (-1)^m\sqrt{4\pi(2-\delta_{m0})}Y_{n,m}(\theta,\lambda)_{OSE} \tag{4}$$

We denote $(-1)^m\sqrt{4\pi(2-\sigma_{m0})}$ as $K_m$, $\frac{h'_n}{1+k'_n}$ as $M_n^1$, $\frac{l'_n}{1+k'_n}$ as $M_n^2$, The three displacement components can then be expressed in terms of fully normalized OSE as follows:

$$
\begin{cases}
\Delta U_r(\theta,\lambda,t) = \operatorname{Re}\sum\limits_{n,m} M_n^1 K_m E_n^m Y_n^m(\Omega) \\
\Delta U_n(\theta,\lambda,t) = -\operatorname{Re}\sum\limits_{n,m} M_n^2 K_m E_n^m \partial_\theta Y_n^m(\Omega) \\
\Delta U_e(\theta,\lambda,t) = \operatorname{Re}\sum\limits_{n,m} M_n^2 K_m E_n^m \dfrac{\partial_\lambda Y_n^m(\Omega)}{\sin\theta}
\end{cases}
, \quad E_n^m = \frac{\Delta C_{nm}(t) - i\Delta S_{nm}(t)}{2} \tag{5}
$$

For calculating the degree-1 GCM, the degree-1 load Love numbers are $h'_1 \approx 0.2857$, $l'_1 \approx 0.1036$, $k'_1 = 0$, following Wang et al. (2012).

When there are $J$ displacement observation time series from different stations:

$$
\mathbf{U} = \mathbf{X} \cdot \mathbf{A} \tag{6}
$$

Here, $\mathbf{U} = [\mathbf{U_r}\ \mathbf{U_n}\ \mathbf{U_e}]^T$, $\mathbf{U_{r,n,e}} = [u_1(t)\ \ u_2(t)\ \ u_3(t) \ldots u_J(t)]^T$ is the displacement observation vector at a given time $\boldsymbol{t}$, $\mathbf{A} = [A_{L-l}e^{i\sigma_{L-l}t}\ \ A_{L-l+1}e^{i\sigma_{L-l+1}t} \ldots A_{L+l}e^{i\sigma_{L+l}t}]^T$ is a $2L+1$ dimensional complex amplitude vector corresponding to motion of degree $L$, and $\mathbf{X}$ is a combined matrix, composed of spherical harmonics $Y_{nm}$, $\partial_\theta Y_{nm}$, and $\partial_\lambda Y_{nm}/\sin\theta$,

$$
\mathbf{X} = \begin{bmatrix}
M_1^1 Y_1^{-1}(\mathbf{\Omega}_1) & M_1^1 Y_1^0(\mathbf{\Omega}_1) & M_1^1 Y_1^1(\mathbf{\Omega}_1) & \cdots & M_L^1 Y_L^L(\mathbf{\Omega}_1) \\
\vdots & \vdots & \vdots & \ddots & \vdots \\
M_1^1 Y_1^{-1}(\mathbf{\Omega}_J) & M_1^1 Y_1^0(\mathbf{\Omega}_J) & M_1^1 Y_1^1(\mathbf{\Omega}_J) & \cdots & M_L^1 Y_L^L(\mathbf{\Omega}_1) \\
-M_1^2 \partial_\theta Y_1^{-1}(\mathbf{\Omega}_1) & -M_1^2 \partial_\theta Y_1^0(\mathbf{\Omega}_1) & -M_1^2 \partial_\theta Y_1^1(\mathbf{\Omega}_1) & \cdots & -M_L^2 \partial_\theta Y_L^L(\mathbf{\Omega}_1) \\
\vdots & \vdots & \vdots & \ddots & \vdots \\
-M_1^2 \partial_\theta Y_1^{-1}(\mathbf{\Omega}_J) & -M_1^2 \partial_\theta Y_1^0(\mathbf{\Omega}_J) & -M_1^2 \partial_\theta Y_1^1(\mathbf{\Omega}_J) & \cdots & -M_L^2 \partial_\theta Y_L^L(\mathbf{\Omega}_J) \\
M_1^2 \dfrac{\partial_\lambda Y_1^{-1}(\mathbf{\Omega}_1)}{\sin\theta} & M_1^2 \dfrac{\partial_\lambda Y_1^0(\mathbf{\Omega}_1)}{\sin\theta} & M_1^2 \dfrac{\partial_\lambda Y_1^1(\mathbf{\Omega}_1)}{\sin\theta} & \cdots & M_L^2 \dfrac{\partial_\lambda Y_L^L(\mathbf{\Omega}_1)}{\sin\theta} \\
\vdots & \vdots & \vdots & \ddots & \vdots \\
M_1^2 \dfrac{\partial_\lambda Y_1^{-1}(\mathbf{\Omega}_1)}{\sin\theta} & M_1^2 \dfrac{\partial_\lambda Y_1^0(\mathbf{\Omega}_1)}{\sin\theta} & M_1^2 \dfrac{\partial_\lambda Y_1^1(\mathbf{\Omega}_1)}{\sin\theta} & \cdots & M_L^2 \dfrac{\partial_\lambda Y_L^L(\mathbf{\Omega}_1)}{\sin\theta}
\end{bmatrix}
$$

When $N \geq 2L+1$, the amplitude vector $\mathbf{A}$ can be determined using the least-squares method, as shown in Equation 7.

$$\mathbf{A} = \left( \mathbf{X}^T \mathbf{P} \mathbf{X} \right)^{-1} \mathbf{X}^T \mathbf{P} \mathbf{U} \tag{7}$$

Here, the diagonal matrix $\mathbf{P}$ serves as the weighting matrix. Based on the above, a complete time series can be constructed. When solving for multiple degrees, the results can be linearly combined. For further details on the OSE method, refer to Ding et al. (2021a) and Ding (2024).

Based on the relationship constructed in Equation (5), the three displacement components expressed by OSE already include the normalization factors and load Love numbers. By jointly solving the three GPS displacement components, the direct OSE results can be related to the Stokes coefficients as follows:

$$\begin{cases} C_n^0 = 2K_m E_n^0 \\ C_n^m = \left[ K_m E_n^{-m} + (-1)^m K_m E_n^m \right] \\ S_n^m = i \left[ (-1)^m K_m E_n^m - K_m E_n^{-m} \right] \end{cases} \tag{8}$$

By applying the above conversion to the degree-1 OSE results and then multiplying by $\sqrt{3}a$, the desired GCM components can be obtained.

## 3 GPS Data

The GPS position time series used in this study are daily solutions provided by the Jet Propulsion Laboratory (JPL). This dataset has been corrected for explicitly modeled signals are expressed at CM, including solid Earth tides, pole tides, and ocean tidal effects (Ding et al., 2024; Razeghi et al., 2019), but still contains linear trends, coseismic displacements, offsets, and non-tidal loading effects (HYDL, NTAL, NTOL). The non-tidal loading corrections applied in this study were obtained from the GFZ loading products in the center of figure (CF) frame. In this frame, the degree-1 response is implemented through a dedicated definition of degree-1 load Love numbers and does not include the rigid translational component associated with geocenter motion. Therefore, these corrections mainly represent elastic surface deformation and are not expected to systematically remove the geocenter motion signal (Dill, R. and H., 2013).

Currently, JPL provides approximately 2,860 GPS stations for download. Considering the temporal coverage and robustness required by the OSE method, we chose the period 1996–2024. After accounting for data gaps, 1,212 GPS stations were initially chosen. Local displacements caused by non-tidal atmospheric, oceanic, and hydrological loading (degree $\geqslant 2$) were removed to eliminate known signals in GPS, allowing more accurate retrieval and assessment of GCM and its annual signals (Ries, 2016). Following strategies from previous studies (Razeghi et al., 2019), stations exhibiting obvious anomalies were further excluded. Specifically, theoretical GPS displacement time series were synthesized using degree 1–60 spherical harmonic coefficients (available from CSR, GFZ, and JPL at https://icgem.gfz-potsdam.de/sl/temporal), and were compared with the corresponding observations at each station. Overall, most stations showed high consistency in phase and amplitude, while a few exhibited phase reversals, amplitude differences, or weak correlations, likely because of non-mass loading effects or local noise. To ensure robustness, 1,117 station series were retained, with linear trends and offsets further removed. In regions with overly dense stations (particularly western USA and western Europe), a subset of 294 stations was finally selected. For these sequences, obvious offsets and coseismic displacements were corrected using Tsoft (Van Camp & Vauterin, 2005) , which efficiently handles spikes and local details without overprocessing the data. The final distribution of the selected GPS stations is shown in Figure 1.

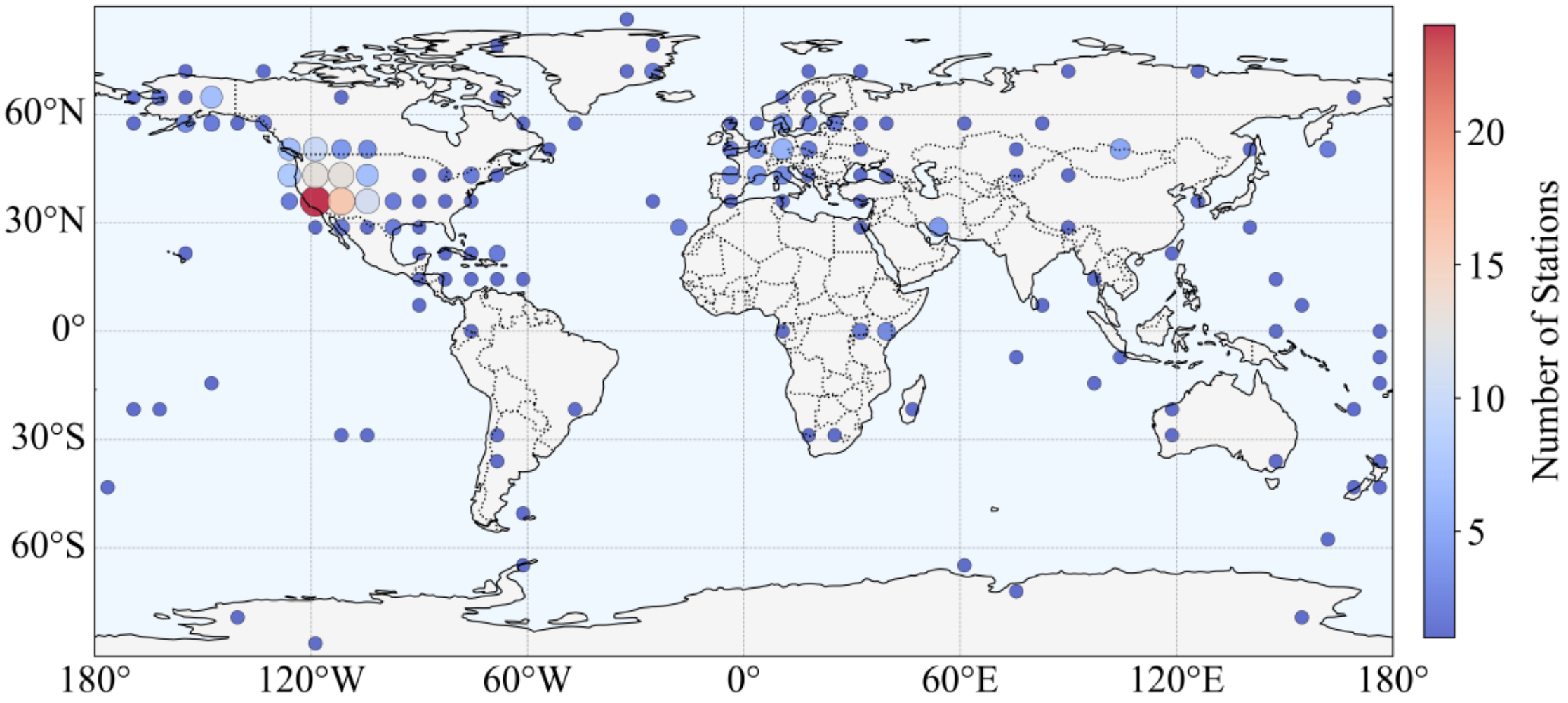

**Figure 1.** Distribution of 294 GPS stations, selected based on spatial coverage and data quality. To avoid overlap and ensure clarity, station density is shown using a combination of marker size and color gradient.

## 4 GCM from GPS observations based on OSE

In theory, detecting changes in the Earth's CM primarily focuses on low-degree terms, which reflect the intrinsic properties of the Earth system and large-scale effects. Based on the displacement observations from the 294 preprocessed GPS stations, we evaluated OSE results considering maximum degrees up to 5. The results indicate that including degrees up to 3 produces the optimal OSE solution, significantly better than using only degree 1, and yields a higher SNR than results considering only degrees 1–2. OSE results including degrees 1–4 show slightly lower SNR compared to the 1–3 degree solution, but the main signals, such as annual and semi-annual variations, remain relatively stable; including up to degree 5 further decreases SNR. Therefore, consistent with the findings of Lavallée et al. (2006), we also find that considering degrees 1–3 in OSE is sufficient to robustly retrieve degree-1 motion-related information.

To assess the reliability of the GPS-GCM results derived from OSE, we first use related products from CSR and JPL as references. SLR-GCM is provided by the Center for Space Research (CSR)(https://download.csr.utexas.edu/pub/slr/geocenter/), and is based on detrended GCM time series derived from LAGEOS1 + LAGEOS2 from 1998 to the present, updated approximately every 60 days. JPL TN13-GCM (hereafter referred to as GRACE-GCM) is derived from degree-1 coefficients (detrend) of TN13 (JPL)(https://grace.jpl.nasa.gov/data/get-data/geocenter/). The GPS-GCM, SLR-GCM, and GRACE-GCM results are shown in Figure 2. In addition, we also compare with GCM series from Cheng et al. (2024) and Nie et al. (2025), shown in Figure S1 of the Supporting Information.

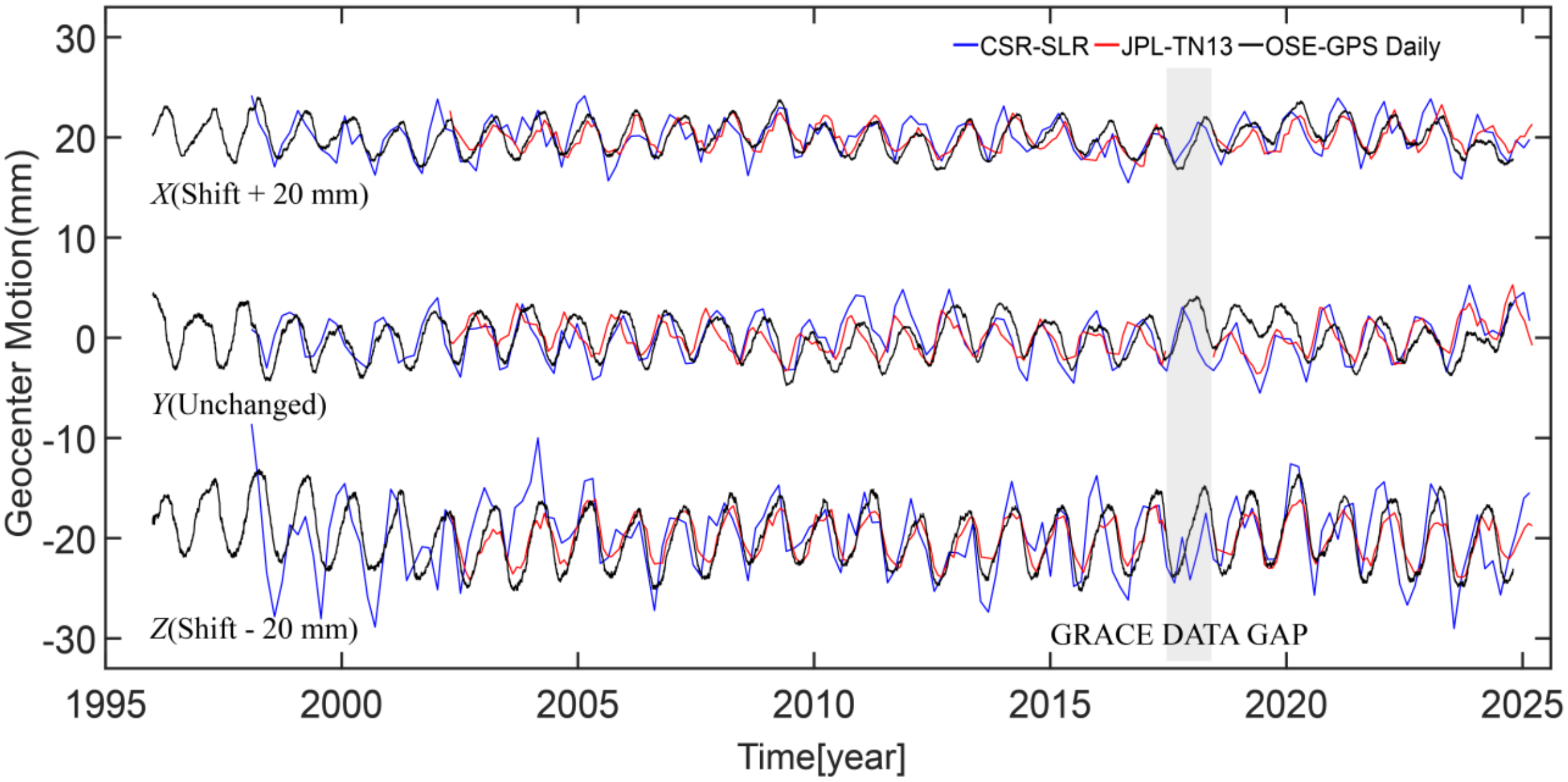

**Figure 2.** Comparison of GCM time series derived from SLR, GRACE, and GPS (this study). X, Y, and Z denote the three components of GCM. GPS-GCM (gray points with black edges), SLR-GCM (blue), and GRACE-GCM (red) are shown. For clarity in comparison, the X and Z components are offset by +20 mm and –20 mm, respectively. The OSE-derived GPS-GCM is generally consistent with CSR and JPL results, representing the longest and most up-to-date GPS-derived series to date, with daily resolution and without data gaps.

Figure 2 shows the GCM independently retrieved from GPS using OSE (1996–2024), GRACE-GCM (2002–2024), and SLR-GCM (1998–2024). Overall, the three techniques exhibit broadly consistent temporal variations in the X, Y, and Z components, confirming that GPS observations can independently recover GCM signals induced by global mass redistribution. However, the GPS-GCM derived from OSE demonstrates advantages in annual signal representation, temporal resolution, and stability. The GPS-GCM not only accurately captures interannual variations but also exhibits more robust amplitudes and phases. This indicates that GCM can be reliably estimated using GPS displacement observations alone, whereas previous studies generally considered multi-technique observations necessary. It should be noted that, because the GPS displacement time series were detrended, the OSE-derived GPS-GCM mainly represents the non-secular component of geocenter motion, including seasonal and interannual variability, rather than the long-term secular trend. Notably, the OSE-derived GPS-GCM series fully and accurately fills gaps in the GRACE-GCM during the GRACE–FO period and effectively suppresses jumps and outliers in the SLR-GCM series for certain anomalous years (e.g., 2000, 2004, 2013, 2020, 2022, and 2023), further demonstrating the stability and reliability of the method.

Because GPS-GCM offers continuous coverage with high temporal resolution (daily), it provides long-term, uninterrupted GCM time series. This feature effectively compensates for the limitations in temporal sampling of SLR (30–60 days) and GRACE (monthly) as well as data gaps caused by mission interruptions. The daily GCM variations derived from OSE are currently unavailable from GRACE or SLR. Moreover, OSE-GPS can provide reliable data support for studies involving GRACE-related interpolation, downscaling, and replacement of low-degree terms, and it also contributes positively to the accurate determination and robust maintenance of the reference frame.

To further assess the performance of the OSE method in signal extraction and noise suppression relative to other techniques, we conducted a frequency-domain analysis of GPS-GCM, SLR-GCM, and GRACE-GCM time series, as shown in Figure 3. Additionally, we supplemented this with the frequency-domain results of Cheng et al. (2024) and Nie et al. (2025), presented in Figure S2 of the Supporting Information.

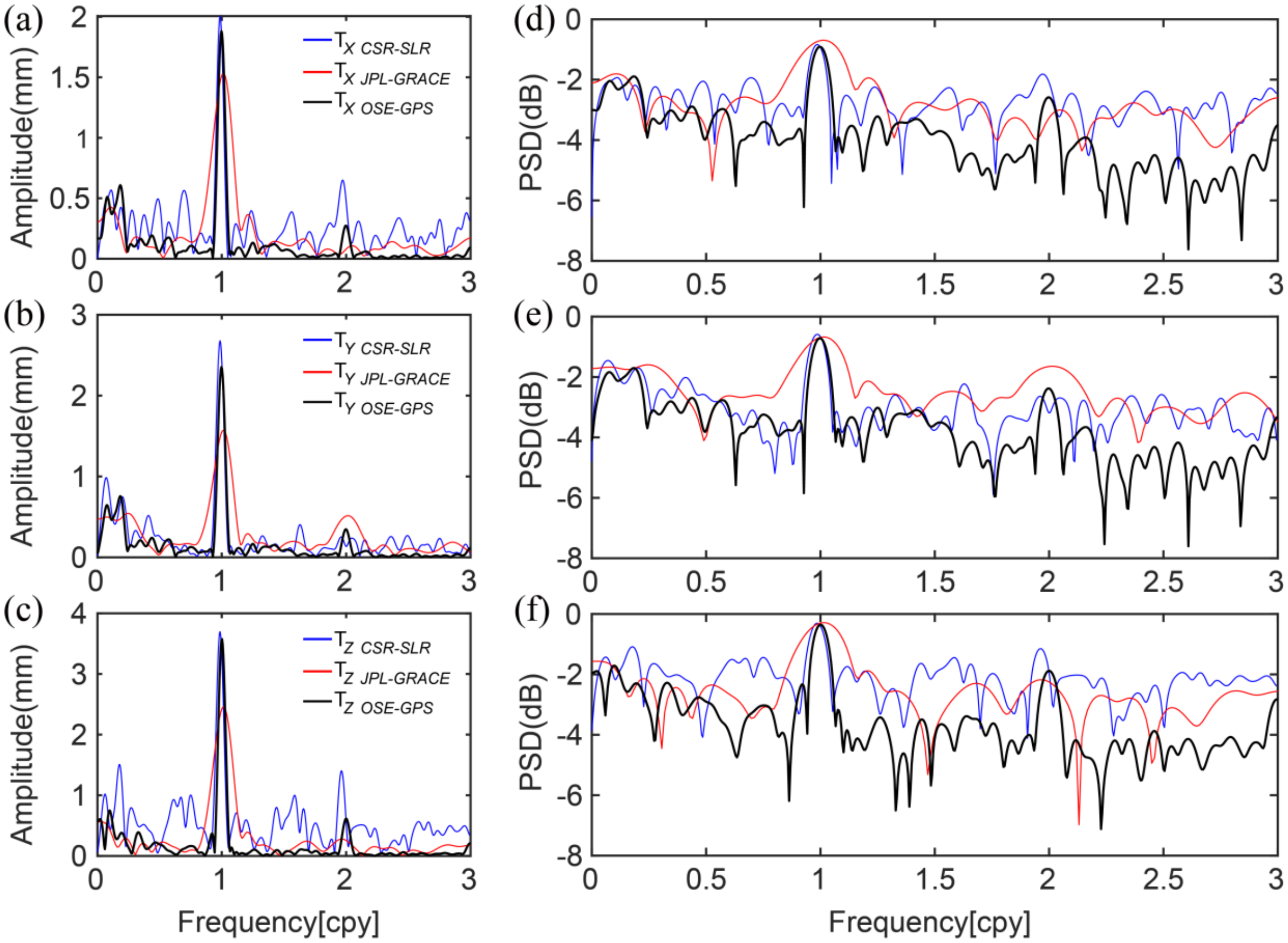

**Figure 3.** Figure 3. Amplitude spectra (a–c) and power spectra (d–f) of geocenter motion (GCM) independently derived from GPS, SLR, and GRACE, showing the X, Y, and Z components. The OSE-derived GPS solution exhibits annual and semiannual spectral peaks comparable to those of the SLR solutions, together with relatively lower background spectral amplitudes and power outside the dominant seasonal bands.

The amplitude spectra (Figures 3a–c) show that, for the annual signal, the GPS-derived GCM estimates in the X, Y, and Z components are comparable to those from SLR, whereas the annual amplitudes estimated from GRACE are generally smaller. For the semiannual signal, the GPS-derived GCM lies between the SLR- and GRACE-derived estimates. The OSE-derived GCM preserves amplitudes comparable to those of SLR at the dominant annual and semiannual frequencies while exhibiting consistently lower background spectral amplitudes. The corresponding power spectral densities (PSDs) also show reduced background spectral energy relative to the other solutions. These spectral characteristics are consistent with the interpretation that the OSE solution preserves the dominant GCM signals while reducing background spectral energy. This interpretation is further supported by the validation experiments presented in Supporting Information Figures S6 and S7, which demonstrate that the OSE method effectively recovers the target GCM signals without attenuating the high-frequency temporal variations associated with geocenter motion.

The power spectra (Figures 3d–f) further illustrate two notable characteristics of the GPS-derived GCM. First, the dominant annual and semiannual peaks are well preserved, with frequencies remaining close to the nominal annual and semiannual cycles and comparable to those derived from SLR and GRACE. Second, the GPS-derived GCM exhibits consistently lower background spectral power outside the dominant periodic bands than the SLR- and GRACE-derived solutions. These spectral characteristics suggest that the OSE method effectively preserves the dominant GCM signals while reducing background spectral energy. This interpretation is further supported by the synthetic validation experiments, which demonstrate that the OSE method effectively recovers signal components over a broad range of temporal frequencies. Consequently, when genuine high-frequency temporal variations are present in the target GCM signal, these variations are recovered rather than attenuated by the OSE method.

In addition, because the impacts of draconitic errors and thermoelastic deformation on the geocenter motion (GCM) estimates are limited, these effects were not explicitly corrected in the main GCM solutions presented in the manuscript. Nevertheless, corresponding analyses and comparison results are provided in the Supporting Information (Figure S3).

Regarding draconitic errors, our experiments indicate that their influence on the OSE-derived GCM is negligible. The OSE method is particularly well suited for extracting time-varying signals associated with fixed spherical harmonic degrees, whereas draconitic errors do not correspond to a specific and stable spherical harmonic degree. As a result, OSE has an inherent advantage in suppressing interference signals whose spatial patterns are not degree-consistent or lack global spatial coherence. Detailed experimental results are shown in Figure S3 in the Supporting Information.

Regarding thermoelastic deformation, the effect can be traced to the half-space heat conduction model proposed by Dong et al (2002). and the spherical solution developed by Fang et al. The latter is generally consistent with the half-space heat conduction model in the vertical component, while providing improved constraints for the horizontal components(Dong et al., 2002; Fang et al., 2014). The half-space heat conduction model primarily represents vertical thermoelastic deformation, whereas the spherical solution simultaneously accounts for both horizontal and vertical displacements. Fang et al. (2014) also noted that the dominant thermoelastic effect remains in the vertical direction. Based on the spherical model, we found that the largest vertical thermoelastic deformation is concentrated in eastern Siberia, Russia (60°–70°N, 120°–150°E), as shown in Figure S4 in the Supporting Information(Fang et al., 2014).

Based on the spherical solution model, we found that the vertical thermoelastic deformation is mainly concentrated in eastern Siberia, Russia (60°–70°N, 120°–150°E), as shown in Figure S4. For the GPS stations used in this study, approximately 99.64% exhibit thermoelastic deformation smaller than 0.5 mm in the east component, 96.94% exhibit deformation smaller than 0.5 mm in the north component, and 96.94% exhibit deformation smaller than 0.5 mm in the vertical component, while only about 0.68% of the stations show vertical deformation exceeding 1 mm. The resulting impact on geocenter motion is therefore limited, and no significant effect was identified in this study. Nevertheless, results that include the thermoelastic deformation correction are provided in Figure S5 of the Supporting Information.

To further demonstrate the validity and accuracy of the OSE method, we have additionally included synthetic experiments to illustrate its ability to separate and extract target signals, as well as to detect high-frequency signals. More details are provided in Figures S6 and S7 and Table S1 of the Supporting Information.

One of the key tasks in studying GCM is the accurate assessment of its annual amplitudes and phases, which contributes to a more precise understanding of GCM variability and supports the dynamic maintenance of high-precision reference frames. Reviewing previous GCM estimates, it is found that the annual and semiannual signals derived from SLR exhibit slight phase shifts, likely due to network effects inherent to the SLR technique, which can cause phase deviations of up to approximately 30 days (Collilieux et al., 2009). Therefore, the GPS-GCM derived in this study demonstrates improved accuracy and robustness, and the stability and noise resilience of its annual signal are further evaluated using Morlet wavelet analysis, as shown in Figure 4.

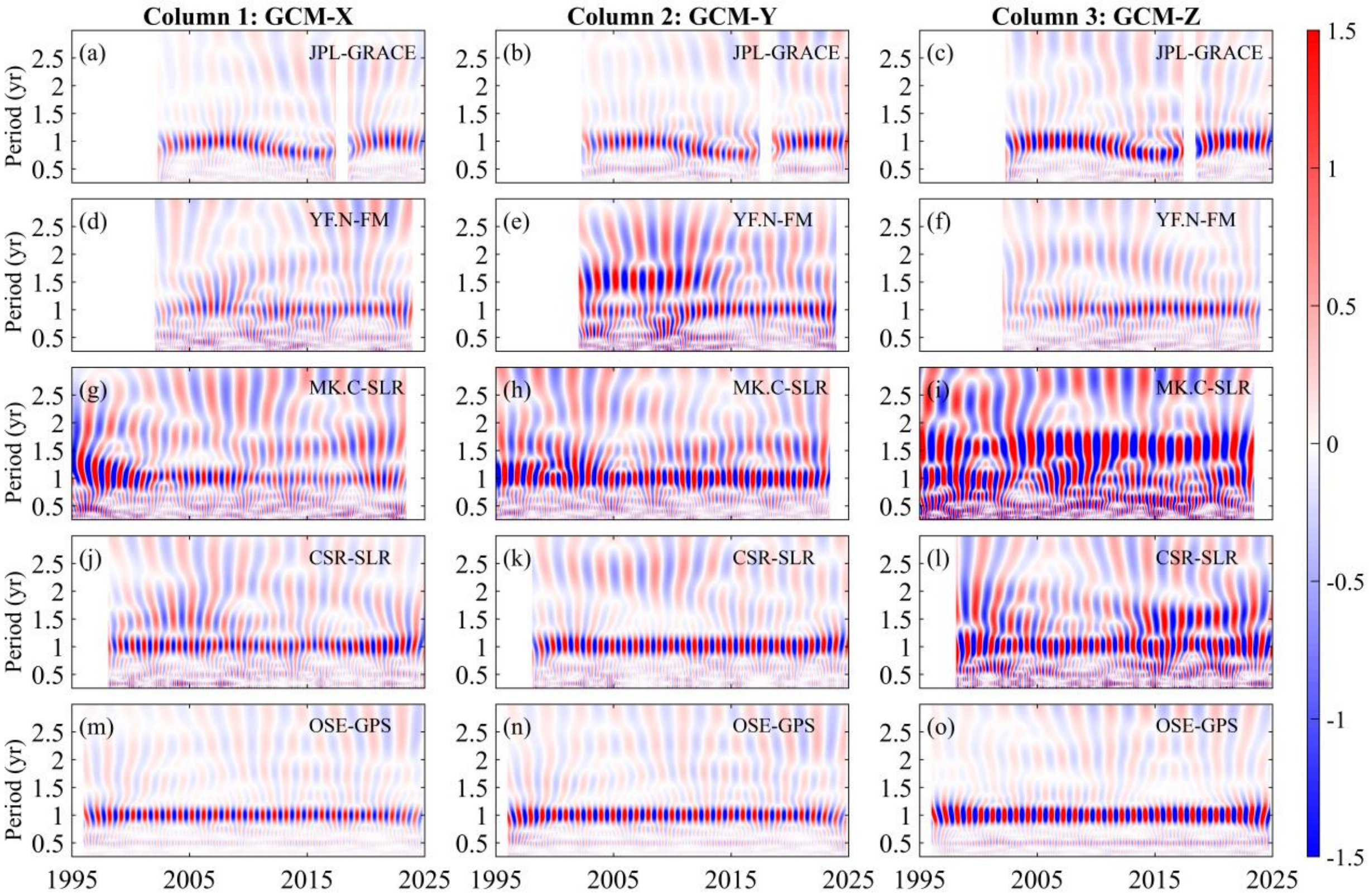

**Figure 4.** Figure 4. Morlet wavelet spectra of the GCM X, Y, and Z components derived from JPL-GRACE (TN13), Nie-FM-COMB, Cheng-SLR, CSR-SLR, and OSE-GPS. The OSE-GPS solution exhibits comparatively more stable annual and semiannual spectral features and reduced spectral energy outside the dominant periodic bands relative to the comparison solutions.

Wavelet analysis indicates that the annual GCM signals derived from GRACE exhibit pronounced fluctuations and variability (Figures 4a–c), with periods of satellite mission interruption not shown, where distortions due to the lack of observational constraints are evident. In Nie et al. (2025), the GCM-X and GCM-Y components exhibit slightly elevated noise levels during 2005–2010, with the Y component being more pronounced, as also seen in Supporting Information Figure S1. During this period, the GCM-Y component shows aliasing in the ~0.5 yr, ~1 yr, and ~1.5 yr bands (Figure 4e). The Z component of the Cheng-SLR GCM shows enhanced energy at ~1.5 yr exceeding that at ~1 yr, thereby affecting the stability of the dominant annual signal (Figure 4i). CSR-SLR effectively reduces ~1-yr aliasing in the GCM-Z component, providing more accurate and stable primary signals across all three GCM components compared to the previous three datasets, although residual ~1.5-yr signals persist in Z during 2014–2025 (Figures 4j–l). In contrast, the GCM annual signal derived from OSE-GPS is stable and well defined, with effective separation of interfering signals and suppression of noise, resulting in a cleaner and more robust GCM estimate. In addition, the semiannual component derived from OSE-GPS appears as a more stable and continuous spectral feature than those obtained using the other methods.

When geocenter motion is estimated from GPS observations, the signal is primarily driven by externally forced mass redistribution processes and is therefore expected to contain a pronounced annual component. At the same time, systematic errors and non-target signals that do not share the spatial pattern of degree-1 may contaminate the estimated geocenter motion if they are not effectively separated. The OSE method is designed to isolate signals associated with fixed spherical harmonic degrees while separating non-target spatial components. Consequently, the spectral characteristics presented here are consistent with the expected behavior of the OSE method. However, these characteristics should be regarded as supporting evidence rather than definitive proof of higher accuracy, since the true geocenter motion is not known a priori.

Furthermore, we compared the annual amplitudes and phases of the GPS-GCM obtained in this study with those from previous studies (Altamimi et al., 2016; Cheng et al., 2013; Sun et al., 2016; Swenson et al., 2008; Wei et al., 2025; Wu et al., 2015; Wu et al., 2010). The annual amplitudes of GPS-GCM in the X, Y, and Z directions are $1.86 \pm 0.10$ mm, $2.32 \pm 0.11$ mm, and $3.57 \pm 0.10$ mm, respectively. Previous estimates show considerable variation, roughly ranging from 1.1–2.9 mm in X, 1.8–3.4 mm in Y, and 1.9–5.7 mm in Z. Detailed annual signal parameters are listed in Table 1.

Table 1. Comparison of Annual Amplitudes and Phases of GCM

| | X | | Y | | Z | |
|---|---|---|---|---|---|---|
| | Amp (mm) | Phase(°) | Amp (mm) | Phase(°) | Amp (mm) | Phase(°) |
| INV GRACE (Swenson et al., 2008) | 1.9 ± 0.1 | 53 ± 3 | 2.5 ± 0.1 | 319 ± 2 | 1.9 ± 0.1 | 65 ± 4 |
| INV SLR & GPS (Collilieux et al., 2009) | 1.3 ± 0.3 | 6 ± 14 | 3.0 ± 0.3 | 338 ± 6 | 4.6 ± 0.2 | 23 ± 3 |
| SLR (Cheng et al., 2013) | 2.9 ± 0.4 | 36 ± 3 | 2.6 ± 0.2 | 310 ± 2 | 4.2 ± 0.3 | 33 ± 2 |
| ILRS/ITRF (4-Tech) (Altamimi et al., 2016) | 2.6 ± 0.1 | 46 ± 3 | 2.9 ± 0.1 | 320 ± 2 | 5.7 ± 0.2 | 28 ± 2 |
| KALREF & GRACE (Wu et al., 2017) | 1.3 ± 0.1 | 46 ± 4 | 3.0 ± 0.1 | 330 ± 2 | 3.3 ± 0.2 | 26 ± 3 |
| SLR(LAG12-H1) (Kang et al., 2019) | 1.1 ± 0.1 | 65 ± 6 | 3.4 ± 0.1 | 325 ± 6 | 2.9 ± 0.1 | 22 ± 6 |
| SLR (Cheng, 2024) | 1.6 ± 0.3 | 37 ± 11 | 1.9 ± 0.3 | 296 ± 9 | 1.59 ± 0.6 | 23± 20 |
| GRACE (FM SLR-COMB) (Nie et al., 2025) | 1.26± 0.23 | 84 ±10 | 1.51 ± 0.29 | 298 ± 14 | 1.56 ± 0.5 | 98 ± 18 |
| GNSS (gcm3) (Wei et al., 2025) | 1.8 ± 0.15 | 232 ± 5 | 3.9 ± 0.14 | 141± 4 | 4.9 ± 0.2 | 221 ± 4 |
| SLR (CSR. 2025) | 2.0 ± 0.15 | 49 ± 4 | 2.7 ± 0.1 | 320 ± 3 | 3.6 ± 0.3 | 35± 4 |
| GRACE (JPL TN 13. 2025) | 1.5 ± 0.1 | 98 ± 3 | 1.8 ± 0.1 | 296 ± 3 | 2.6 ± 0.1 | 78 ± 2 |
| OSE-GPS (This study) | 1.86 ± 0.10 | 46 ± 3 | 2.3 ± 0.11 | 316 ± 4 | 3.57 ± 0.10 | 41 ± 3 |

Table 1 presents a partial summary of existing GCM studies, with studies that show large differences compared to CSR results not included. The table primarily includes GCM products released by international institutions, along with other studies that have made notable contributions. Meanwhile, the estimated annual amplitudes and phases are illustrated in Figure 5.

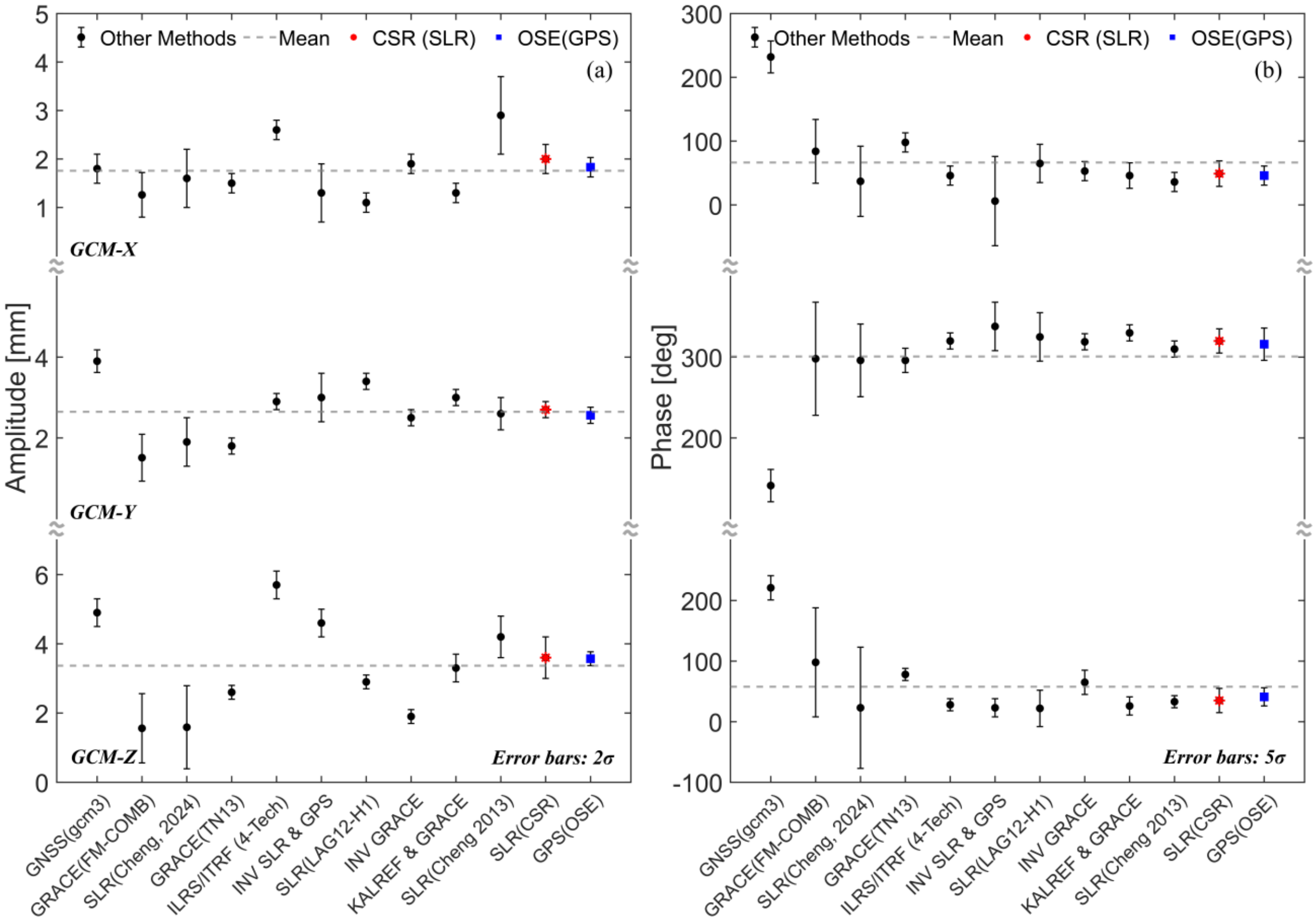

**Figure 5.** Statistics of the annual amplitudes and phases of GCM from various studies and institutions. The results of this study are close to the average values and show the highest consistency with CSR results, further confirming the reliability of the OSE-GPS estimates. Panel (a) shows the annual amplitude estimates (mm) in the X, Y, and Z directions, while panel (b) shows the corresponding phase estimates (deg). Dashed lines indicate the mean amplitude and phase for each direction across the listed GCM datasets. Each estimate is shown with its associated uncertainty. Error bars represent $2\sigma$ uncertainties for amplitudes (approximately 95% confidence intervals) and $5\sigma$ uncertainties for phases. Red indicates CSR (SLR) results, and blue indicates GPS-GCM (OSE) results.

In Figure 5, the amplitudes (Fig. 5a) and phases (Fig. 5b) are arranged according to the combined absolute deviations from CSR in the X, Y, and Z directions, decreasing from left to right. To quantify the actual performance of each method, the absolute deviations are normalized to a consistent unit scale, with smaller values indicating closer agreement with CSR (see Table 2). Compared with other techniques, the OSE-derived GPS-GCM annual amplitude estimates are closest to the mean line in all three directions and show the smallest deviation from CSR (~7%), indicating overall superior performance.

Table 2. Normalized Results of Amplitude Deviation and Phase Difference

| | Amp_X | Amp_Y | Amp_Z | Phase_X | Phase _Y | Phase _Z | Composite Score (%) |
|---|---|---|---|---|---|---|---|
| INV GRACE | 0.11 | 0.17 | 0.81 | 0.02 | 0.01 | 0.12 | 19% |
| INV SLR & GPS | 0.78 | 0.25 | 0.48 | 0.23 | 0.10 | 0.42 | 25% |
| SLR (Cheng et al.) | 1.00 | 0.08 | 0.29 | 0.07 | 0.06 | 0.35 | 14% |
| ILRS/ITRF (4-Tech) | 0.67 | 0.17 | 1.00 | 0.02 | 0.00 | 0.39 | 26% |
| KALREF & GRACE | 0.78 | 0.25 | 0.14 | 0.02 | 0.06 | 0.40 | 14% |
| SLR (LAG12-H1) | 1.00 | 0.58 | 0.33 | 0.09 | 0.03 | 0.43 | 24% |
| SLR (Cheng) | 0.44 | 0.67 | 0.96 | 0.07 | 0.13 | 0.42 | 37% |
| GRACE (Nie et al.) | 0.82 | 0.99 | 0.97 | 0.19 | 0.12 | 0.12 | 39% |
| GNSS (gcm3) | 0.22 | 1.00 | 0.62 | 1.00 | 1.00 | 1.00 | 77% |
| GRACE (JPL TN13) | 0.56 | 1.00 | 0.48 | 0.27 | 0.13 | 0.03 | 31% |
| GPS (OSE) | 0.15 | 0.33 | 0.01 | 0.02 | 0.02 | 0.04 | 7% |

# 5 Discussion and Conclusion

This study employs the OSE method to recover daily-scale geocenter motion (GCM) from three-component GPS surface displacement observations. The resulting GCM agrees with SLR-GCM (CSR) and GRACE-GCM (JPL TN13) solutions, demonstrating that OSE-GPS can provide physically consistent GCM estimates. Compared with SLR and GRACE, the OSE-GPS solution exhibits improved stability and enhanced noise suppression. By extracting globally coherent signals across the GPS network, the OSE method effectively reduces high-frequency perturbations, producing a more stable GCM time series. The recovered annual signals show noise levels of ~0.14 mm, ~0.06 mm, and ~0.05 mm in the 0–1 cpy, 1–2 cpy, and 2–3 cpy bands, respectively, clearly lower than CSR-SLR.

The annual component of the GCM recovered by OSE exhibits a dominant frequency close to the theoretical 1 cpy, consistent with annual mass redistribution within the Earth system. In contrast, the annual signal derived from SLR shows a slight deviation from 1 cpy, which can be attributed to observation gaps and network effects caused by sparse and uneven station distribution. Continuous GPS observations combined with the array-based OSE framework effectively alleviate these limitations. Despite the highly uneven global distribution of GPS stations, particularly over the oceans, the OSE method remains capable of recovering a stable and physically reasonable annual GCM signal. This highlights the advantage of OSE in estimating low-degree spherical harmonic coefficients that are representative of global-scale mass variations.

The low-degree coefficients derived from OSE-GPS have a clear observational interpretation, as they are directly constrained by measured surface displacements rather than indirectly inferred from forward models. This feature is particularly valuable during periods when GRACE or GRACE-FO observations are unavailable, allowing OSE-GPS solutions to provide continuous constraints on large-scale mass variability. Moreover, the OSE method is theoretically capable of preserving sub-seasonal and shorter-period oscillatory signals, provided that such short-period signals are genuinely present in the original time series. This characteristic of the method offers new opportunities for investigating rapidly varying geophysical phenomena.

At the reference frame level, OSE-GPS results also demonstrate potential for joint constraints with VLBI observations. VLBI provides independent sensitivity to long-wavelength deformation and Earth orientation parameters, and its combination with OSE-based GPS solutions is expected to further reduce uncertainties in low-degree coefficients and improve the stability of geocentric reference frames. Further investigation into the optimal strategies for such multi-technique integration is left for future work.

In summary, the OSE method effectively enhances the reliability of global GPS observations in GCM analysis by reducing noise levels, stably recovering low-degree spherical harmonic coefficients, and providing high-temporal-resolution information. This capability extends the applicability of GPS-based geocenter motion estimation. It also provides a new framework for Earth gravity field monitoring and multi-technique joint inversion.

## Author Contributions

Conceptualization, formal analysis, resources, supervision, funding acquisition, H.D.; methodology, J.L. and Z.C.; software, visualization, writing original draft preparation, J.L., validation, H.D. and Z.C; investigation, J.L. and H.D.; data curation, J.L.; project administration, H.D., Z.C., W.J., and J.C.L.; writing, J.L, Z.C, and H.D.

## Data Availability Statement

The geocenter motion estimates generated in this study are available from the associated dataset (Li & Ding, 2026). The non-tidal loading model data used in this study are available from GFZ Data Services (Thomas et al., 2022). The GNSS displacement time series used in this study are available from JPL (Heflin et al., 2019). The 60-day SLR geocenter solutions provided by CSR are used for comparison (Ries, 2016). The GRACE-based geocenter motion estimates are derived from the degree-1 coefficients provided in JPL Technical Note 13 (Landerer, 2024). The SLR geocenter motion estimates obtained using the direct method are available from Cheng (2024). The geocenter motion estimates from Nie et al. (2025) are also considered for comparison. The GRACE spherical harmonic coefficients up to degree and order 60 are distributed by GFZ (Dahle et al., 2019).

## Conflict of interest statement

We declare that we have no conflict of interest.

## Acknowledgments

This study is supported by the National Natural Science Foundation of China (42388102, 42192533, and 42192531) and the Natural Science Foundation of Wuhan (2024040701010027).